\pdfoutput=1
\documentclass[11pt,letterpaper]{article}
\usepackage[T1]{fontenc}
\usepackage{lmodern,microtype}
\usepackage[margin=1in,headheight=15pt,headsep=14pt,footskip=26pt]{geometry}
\usepackage{amsmath,amssymb,array,booktabs,graphicx,xcolor,fancyhdr,caption,float}
\definecolor{ink}{HTML}{163752}
\definecolor{accent}{HTML}{006A68}
\usepackage[colorlinks=true,allcolors=accent,breaklinks=true]{hyperref}
\hypersetup{pdftitle={OpenPDK: Sharing Analog and Digital Circuit Designs in Commercial EDA Flows with an Open-Source PDK Development Kit},pdfauthor={Zuochang Ye}}
\newcommand{\kit}[1]{\texttt{#1}}
\newcommand{\um}{\ensuremath{\mu\mathrm{m}}}
\newcommand{\lead}[1]{\par\noindent\textbf{#1.}\enspace}
\title{OpenPDK: Sharing Analog and Digital Circuit Designs in Commercial EDA Flows with an Open-Source PDK Development Kit}
\author{Zuochang Ye\\[3pt]
\normalsize School of Integrated Circuit, Tsinghua University\\
\normalsize\texttt{zuochang@tsinghua.edu.cn}}
\date{}
\begin{document}
{\color{ink}\maketitle}
\vspace{-1.8em}
\begin{abstract}
Publishing an analog circuit raises two distinct questions. May the
author redistribute the implementation, and can a reader run it without
access to the same foundry kit? Removing the process design kit (PDK)
from a design library can leave process-specific geometry in the release
and unresolved device references at the receiving site. We present
OpenPDK, an open-source software development kit for building synthetic
PDKs that can accompany a public circuit implementation. We review
public kit distributions against the requirements of a commercial
custom design flow. We then describe the generation of OpenAccess
device libraries, parameterized layouts, layer maps, display resources,
models, verification decks, tests and manuals. The release contains a
teaching kit and six planar CMOS variants labeled 180, 130, 90, 65, 40
and 28 nm. We reconstruct all seven and evaluate a five-transistor
amplifier and a five-stage ring oscillator in Virtuoso, Spectre and
Calibre. All 14 layouts pass design rule and connectivity checks.
We compare 63 schematic and extracted operating conditions. On the
same host, a fresh installation from a source-only archive reproduces
the complete oscillator report for the teaching kit byte for byte.
We then ask whether one released definition can also carry a complete
digital implementation flow and thus support mixed-signal design on a
shared process. From the 28\,nm kit we generate 54 standard cells,
verify them with the same unmodified decks, characterize them into
three-corner Liberty views from extracted Spectre simulations, and take
an open-source RV32I processor core through logic synthesis, place and
route, static timing analysis, SDF-annotated gate-level simulation and
full-chip physical verification, ending with no design rule violations
and a \texttt{CORRECT} comparison over 9{,}604 transistors. Combined
with the five-transistor amplifier and oscillator results on the analog
side, these runs demonstrate that a single synthetic process definition,
model set and verification deck family can carry both custom analog and
automated digital flows for mixed-signal experimentation.
The synthetic implementations support public experimentation subject
to design rights and tool licenses. They do not reproduce a particular
foundry process or establish permission to release an existing design.
\end{abstract}

\section{Introduction}
Consider a reader who wants to repeat one experiment from an analog
design paper. The authors report a ring oscillator frequency and show
a layout. The reader would like to quadruple the load on each stage,
extract the interconnect again and measure the frequency. A plotted
waveform cannot answer that question. A simulation deck permits a load
edit but may depend on unavailable models. A layout exchange file
describes shapes but cannot explain which layers are conductors, how
to recognize the transistors, or which parasitics to extract.

An author may be willing to share every original design decision yet
have no authority to redistribute the foundry files on which those
decisions depend. A second laboratory may already license the same
commercial electronic design automation (EDA) tools and still lack the process library. Access
to the editor, access to a process, and permission to publish a design
are separate matters.

Our approach is to develop a public implementation against a process
definition that can travel with it. The contribution is a PDK
development kit, a family of worked implementations, and a set of
experiments that test the handoff from editable design to extracted
simulation. The SDK and examples are available at
\url{https://github.com/ted-team/openpdk}.

The released kits carry analog examples---a five-transistor operational
transconductance amplifier (OTA) and a five-stage ring oscillator---that
exercise the custom analog flow through extracted simulation. A digital
implementation flow consumes a different set of views---standard-cell
layouts, Liberty timing and power tables, LEF abstractions, a technology
file and parasitic lookup tables---and traverses standard-cell
generation, library characterization, logic synthesis, static timing
analysis, place and route, and full-chip physical verification.
Section~\ref{sec:digital} reports a second experiment that derives those
digital views from one released kit and takes an open-source RISC-V
processor core from register-transfer level (RTL) to a checked layout.
The analog and digital experiments share the unmodified process
definition, device models and verification decks and nothing else;
together they establish OpenPDK's process-level usability for
mixed-signal design, where custom analog blocks and synthesized digital
logic must coexist under one consistent PDK.

\section{What can an analog designer share?}
\subsection{The boundary of a public release}
A researcher may own the circuit design and still face restrictions on
releasing a particular implementation. Foundries may require a
nondisclosure agreement (NDA) before granting
access to a PDK. University research guidance identifies access,
publication, sharing and transfer among the conditions researchers
should check in the applicable agreement \cite{ucsb,sbu}. These
conditions vary across institutions, processes and contracts.
A license to run a model inside a laboratory need not grant the right
to put that model in a public archive. Permission to publish a plot
may also differ from permission to release the underlying database.
Each case depends on the actual agreements and design rights.

A layout illustrates why deleting the PDK directory is an insufficient
review procedure. A parameterized cell (PCell) can choose contact
counts, widths, pitches and enclosures from process rules. Flattening
the cell removes its generator but retains the resulting polygons.
A set of devices with different widths can reveal the dimension at
which a contact row is added. A measured spacing alone does not prove
a minimum rule. Repeated geometry can nevertheless convey information
that warrants review. Extracted netlists may also contain process
identifiers, device properties and interconnect data.

\begin{table}[H]
\centering
\caption{A file-level review for a public counterpart of a circuit.
Each row requires both a rights decision and a technical replacement.}
\small
\begin{tabular}{@{}p{.205\linewidth}p{.344\linewidth}p{.366\linewidth}@{}}
\toprule
Artifact & Dependency to inspect & Public implementation \\
\midrule
Schematic & Cell masters, parameters, pin order and model names &
Instantiate released devices and regenerate the source netlist. \\
Layout & Generated shapes, layer meanings, tap and via structures &
Redraw with public PCells and route under the new rules. \\
Verification & Rule decks, extracted elements and comparison logs &
Run new DRC, LVS and extraction on the public geometry. \\
Testbench & Private model paths, corner includes, scripts and data &
Publish authorized stimuli, biases, loads and measurement code. \\
\bottomrule
\end{tabular}
\end{table}

\subsection{Two ways to build a shareable example}
A new study can target a public kit from the outset. Its design,
testbench and process revision can then be reviewed together. For
an existing design the starting point is an authorized description of
the circuit principle and specifications. The designer selects new
devices, chooses sizes and bias points, implements the layout afresh
and measures the new circuit. The result should be identified as a
separate implementation. Its measurements belong to that implementation.

This procedure does not settle ownership of the topology, earlier
work, or third-party intellectual property. The release review must
also cover scripts, repository history and supplementary data. In
particular, changing library names or substituting a model include
does not remove protected geometry from a design.

\clearpage
\section{Coverage of existing public kits}
We reviewed release documentation for representative public processes
and academic kits. We asked whether a reader could obtain the device
views, simulation models, layout generators, physical checks and
extraction rules needed to rerun a custom analog design, and whether
the same procedure extends across the six planar nodes studied here.
This is a review of documented artifacts. We did not install and
benchmark competing kits. An unlisted integration may exist elsewhere.

\begin{table}[H]
\centering
\caption{Representative public distributions. A listed tool interface
indicates documented support within the cited release. It does not
establish coverage of every device or of an entire analog flow.}
\small
\begin{tabular}{@{}p{.205\linewidth}p{.115\linewidth}p{.6\linewidth}@{}}
\toprule
Kit & Node & Publicly documented scope and consequences for reuse \\
\midrule
GF180MCU \cite{gf,iic} & 180 nm & Open MCU process resources. The
GF180MCU-D variant appears in cross-kit open-tool physical regression.\\
SKY130 \cite{sky,skyissue,iic} & 130 nm & Open physical regression exists.
The initial release tracked OpenAccess (OA) cells, Cadence PCells and netlisting
scripts separately. This is a historical integration example.\\
IHP SG13G2 \cite{ihp,iic} & 130 nm & BiCMOS kit with Xschem symbols
and KLayout technology and verification support. Its device mix
also serves RF applications.\\
FreePDK45 \cite{free,ncsu45} & 45 nm & The academic kit documents
Cadence technology resources and Calibre DRC, LVS and xRC. It provides
a substantial commercial-tool precedent at one node.\\
FreePDK15 \cite{ncsu15} & 15 nm & Release 1.0 supplied Virtuoso
resources and Calibre DRC. Its notes flagged unfinished PCells
and deferred HSPICE models, LVS and xRC. Version 1.1 changed
licensing only.\\
ASAP7 \cite{asap,asapdist} & 7 nm & Predictive FinFET kit. The
distribution directs users to obtain Calibre decks separately.
This changes what a single repository checkout supplies.\\
\bottomrule
\end{tabular}
\end{table}

\lead{Where the gap lies}
The IIC regression suite provides concrete evidence of DRC, LVS and
parasitic extraction (PEX) testing for several open-tool configurations
\cite{iic}. The three process families in the first rows span just
two nominal nodes. Moving such an experiment to Virtuoso can require
OA masters, editor callbacks and tool-specific netlisting code even
when the underlying technology is public. Conversely, the academic
kits document substantial commercial-tool support, with differences
in device architecture, packaging and licensing. None of the reviewed
distributions documents one reusable Virtuoso--Spectre--Calibre
procedure for 180, 130, 90, 65, 40 and 28\,nm together.

\lead{Why build an SDK}
PDKMaster represents technology and design objects programmatically
\cite{master}. PROBE3.0 generates technology and library resources for
design--technology studies \cite{probe}. AnalogGym provides circuit
synthesis tasks \cite{gym}. Our focus is the dependency between a
published analog design and the library that a reader must reconstruct.
Adding a node should reuse the design interfaces, checks and
documentation while leaving the process assumptions open to inspection.

\clearpage
\section{Developing a PDK with OpenPDK}
\subsection{From an ordered definition to a device library}
A developer starts with \texttt{python3 -m sdk init study}. This
creates a two-transistor baseline with an initial typical corner and a
manual skeleton. Numbered JSON requests add layers, devices, models
and rules. Each request records its purpose and source. The SDK
combines the sequence into a validated specification. A released kit
stores this history in \texttt{pdk.json}, from which the separate
requests can be recovered. This lets a recipient inspect how a new
device entered the design rather than comparing two opaque library
databases.

For a small extension we added a resistor marker, a sheet resistance
of 250~$\Omega/\square$ and a minimum marker width of 0.45\,\um{}.
The following input was imported with \texttt{sdk add study 10-rpoly.json}.
\begin{small}
\begin{verbatim}
{"goal":"Add a demonstration resistor","source":"Synthetic teaching example",
 "layers":["RES"],"resistors":{"rpoly":{"marker":"RES","sheet":250}},
 "rules":{"RES.W":["width","RES",0.45]}}
\end{verbatim}
\end{small}
The \texttt{check} and \texttt{build} steps accepted the request and
generated a Spectre expression $R=250L/W$ in ohms. A four-square
resistor would therefore be $1\,\mathrm{k}\Omega$. This example tests
extension of an existing device family through the preview stage.
Introducing a new device physics model would also require code for
its parameters, geometry, recognition and verification.

\subsection{Technology, layer mapping and display}
The technology file defines layer identities, purposes, routing
constraints and connectivity. The display resource file
(\texttt{display.drf}) assigns colors, fill patterns and line styles.
A layer-purpose pair in the technology file selects a display packet.
The stream map independently assigns the GDSII layer and datatype.
The distinction is visible in the first metal of \kit{mini}.

\begin{table}[H]
\centering
\caption{First metal in the teaching kit. The technology layer number
is 4, while the stream layer number is 10. A display color cannot
substitute for a layer map.}
\small
\begin{tabular*}{\linewidth}{@{\extracolsep{\fill}}llcl@{}}
\toprule
Editor layer & Purpose & Stream pair & Display RGB \\
\midrule
M1 & drawing & $10/0$ & $(35,206,255)$ \\
M1 & pin     & $10/1$ & $(255,251,227)$ \\
M1 & label   & $10/2$ & $(255,255,255)$ \\
\bottomrule
\end{tabular*}
\end{table}
On stream-out a polygon on M1 drawing enters the conductor layer
read by Calibre. A pin or label on the same visible metal can carry
different semantics. The receiving designer needs the display data
to edit the layout and the stream map to preserve its meaning through
physical verification.

\clearpage
\subsection{Models, netlisting and parameterized layout}
The schematic generator supplies symbols, simulator stop views, component
description format (CDF) data and netlisting instructions. A device
symbol determines which terminal the user connects. The netlisting
interface determines which argument of a model receives that connection.
The two must agree after a design is moved to a new library location.

The generated MOS callbacks couple total width $W$, finger count $N_f$
and finger width $W_f$. Editing $W_f$ snaps it to the grid, enforces a
minimum and updates $W$. The layout PCell uses these parameters to
construct diffusion, gates, contacts and pins. Consider one input
transistor of the teaching amplifier. Its source netlist specifies
$W=8$\,\um{} and $L=0.54$\,\um{}. For eight fingers the corresponding
single-device PCell uses $W_f=1$\,\um{}. In this kit the active length
along the finger array is
\[
  L_{\rm active}=2(0.44)+N_f L+(N_f-1)(0.52)=8.84\ \mathrm{\mu m},
\]
where lengths on the left of the numerical result are in micrometers.
The nine source and drain regions accommodate two contacts each.
A matched differential pair may split and interleave these fingers.
Comparing transistor properties after layout extraction checks whether
the resulting geometry still represents the schematic dimensions.

\lead{Electrical models}
For each slow, typical and fast corner (SS, TT and FF), a Spectre
entry file includes the corresponding BSIM4 model cards and defines
the passive subcircuits. Users can select n-channel and p-channel
devices with standard, low and high threshold options. In \kit{mini},
the polysilicon resistor uses $100L/W$ ohms. The simplified
metal--oxide--metal capacitor model scales with layer count, the
number of gaps between fingers and the effective finger length.
A parameter edit therefore has both an electrical and a geometric
interpretation that can be checked independently.

\subsection{Physical verification and extraction}
\lead{Design rule checking (DRC)}
The generator translates constraints into Calibre SVRF. It distinguishes
minimum width from exact cut size, same-layer from cross-layer spacing,
and enclosure from extension and disjointness. For example, the
\kit{mini} rule for M1 enclosure expands a contact by 60\,nm and reports
any expanded region outside first metal.

\lead{Layout versus schematic (LVS)}
The deck derives devices and conductive paths from the stream layers.
It recognizes gate, source, drain and body regions, distinguishes
threshold markers and checks channel width and length against the
source netlist. Parallel MOS reduction lets multiple physical fingers
compare with one schematic device. Missing substrate contacts and
wrong widths exercise different parts of this comparison.

\lead{Parasitic extraction}
The xRC deck specifies metal sheet resistance, via resistance and
capacitance coefficients. It produces a network for post-layout
simulation. For example, the second metal in \kit{mini} has a sheet
resistance of $1\,\Omega$ per square and an area coefficient of
$0.30\,\mathrm{fF}/\um^2$. We test that coefficient with an
explicit layout change in Section~\ref{sec:electrical}.

\clearpage
\section{Released kits and documentation}
The release at revision \texttt{d020604} \cite{repo} contains the
teaching library \kit{mini} and six synthetic planar CMOS variants.
Each has 17 physical and marker layers, four routing metals, eight
device types, three corners and 44 DRC rules. Table~\ref{tab:kits}
shows why the node label alone is insufficient to reconstruct an
experiment. Even the two 180\,nm-class kits differ in supply and models.

\begin{table}[H]
\centering
\caption{Values from the released definitions and case tables. All
dimensions are in nm. PO is the minimum polysilicon width, CT the
exact contact side, and ENC the minimum M1 enclosure of CT.}
\label{tab:kits}
\small
\begin{tabular*}{\linewidth}{@{\extracolsep{\fill}}lrrrrrrr@{}}
\toprule
Kit & Supply (V) & Grid & PO & CT & M1 width & M1 space & ENC\\
\midrule
mini    & 1.2 &5&180&200&240&240&60\\
mock180 & 1.8 &5&180&200&240&240&60\\
mock130 & 1.2 &5&130&160&180&180&50\\
mock90  & 1.2 &5&90&120&120&120&40\\
mock65  & 1.2 &5&60&90&90&90&30\\
mock40  & 1.1 &5&40&60&70&70&20\\
mock28  & 0.9 &1&28&40&50&50&15\\
\bottomrule
\end{tabular*}
\end{table}

\lead{Two delivery formats}
The \texttt{oa/} tree provides the Cadence OpenAccess library
and associated SKILL, models and Calibre files. The \texttt{ted/} tree
provides a TED TPDK with layer and cell descriptions, mappings, models,
netlisting resources and a source manifest. Both share the process
definition and a \texttt{qa/} directory. The commercial-tool
experiments below use the OA path.

\begin{figure}[H]
\centering
\includegraphics[width=.61\linewidth]{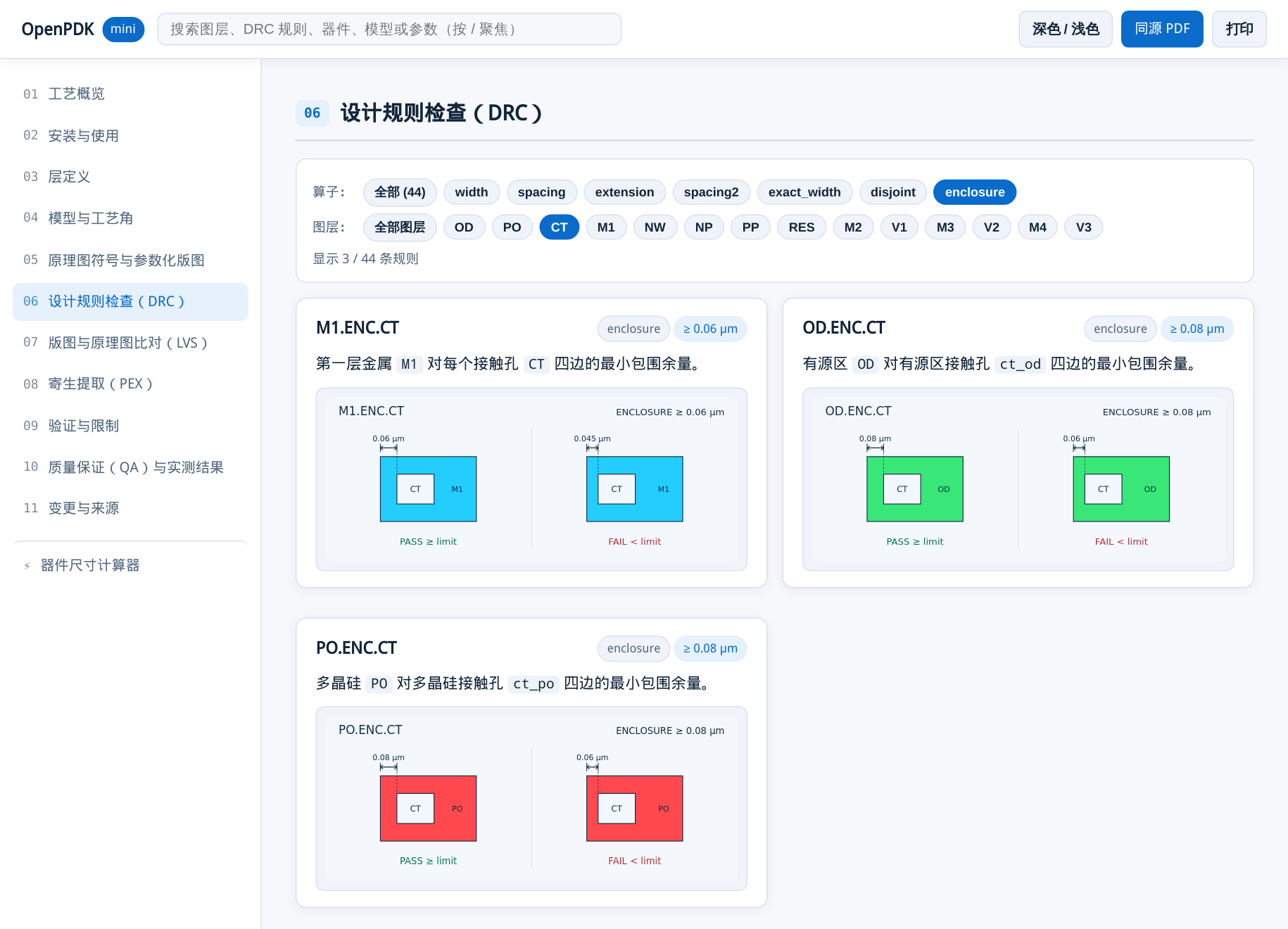}\hfill
\includegraphics[width=.31\linewidth]{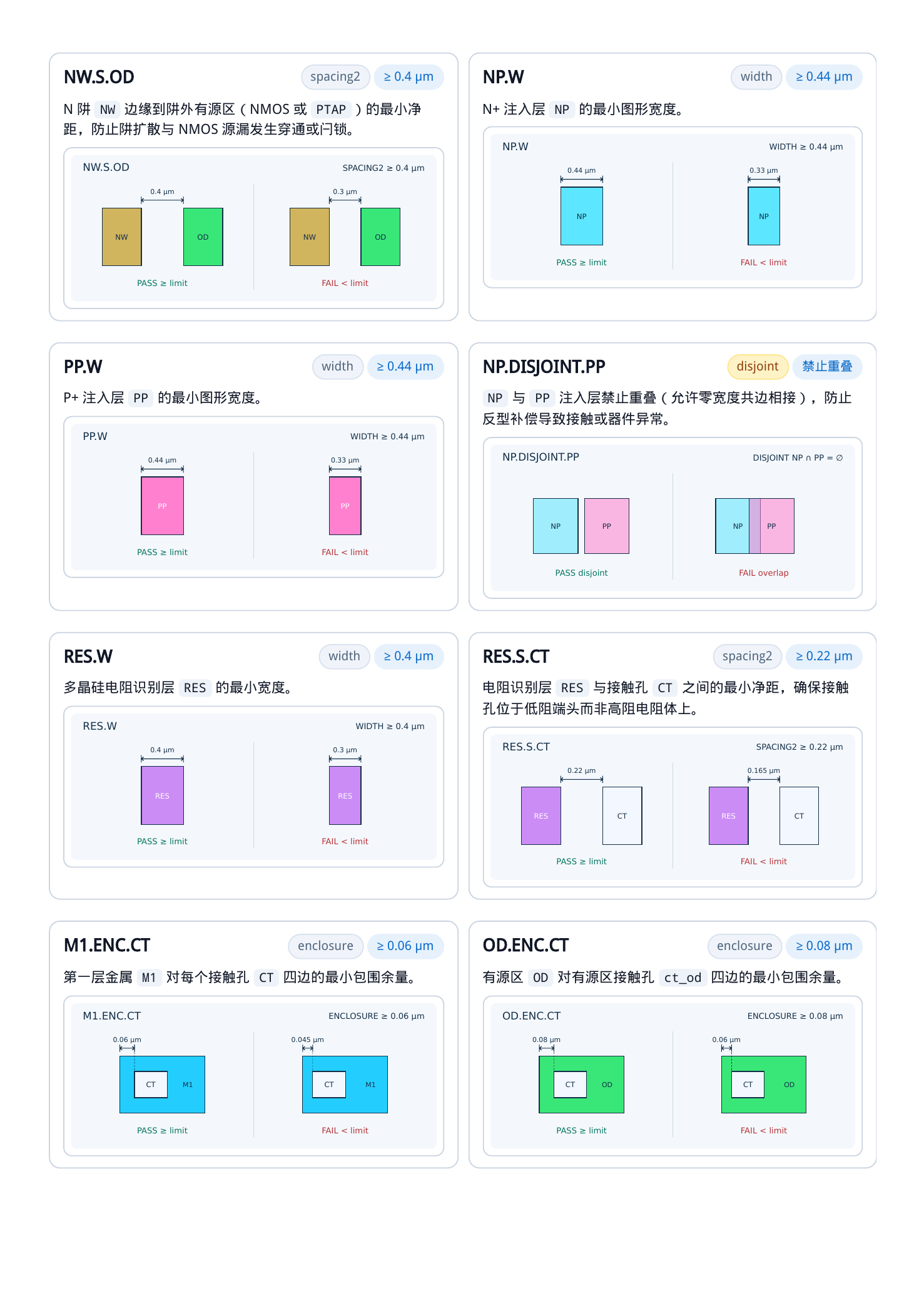}
\caption{Two views of the same rule in the released Chinese-language
\kit{mini} manual. Left, selecting CT and enclosure narrows 44 rules to
three. Right, page 13 of the PDF illustrates passing and failing
geometries. The metal enclosure is 60\,nm and the active enclosure is
80\,nm.}
\end{figure}

\lead{Documentation as a design aid}
Each kit has a 27-page PDF and Markdown source. Running
\texttt{python3 -m sdk serve mini} opens the interactive version.
Its eleven sections cover installation, layers, models, symbols,
PCells, rules, extraction, testing and provenance. The calculator reproduces the finger geometry in Section~4.3.

\clearpage
\section{Quality assurance for a kit that others will reuse}
A published PDK is part of the experimental apparatus. An erroneous
width constraint can change which designs a benchmark accepts.
A missing parasitic can change their ranking even when LVS passes.
We distinguish three kinds of evidence: reconstruction of the
distribution, checks of individual interfaces, and end-to-end circuits.

\lead{Portable reconstruction}
For each kit we expanded the stored history into requests, regenerated
the delivery and compared its portable inventory byte for byte. The
seven comparisons covered 157 entries for \kit{mini} and 154 for
each variant (1,081 in total). Each Markdown manual also matched,
and all seven documentation checks passed. Native OA database bytes,
browser rendering and PDF bytes are outside this comparison.
A separate Virtuoso rebuild verified 32 symbol and stop views per kit.
One \kit{mock28} attempt timed out after 180\,s and passed on retry.

\lead{What the QA plans contain}
The generated plans list 482 cases for \kit{mini} and 481 per variant.
They cover technology and display settings, parameter edits and
restoration, pin and terminal consistency, stream mapping, model
responses, physical checks, circuit examples and delivery. A case
specifies the stimulus and expected outcome. We executed the subset described below and the reconstruction checks above.

\subsection{A rule can be too permissive}
A nominal circuit supplies only examples of geometry that should pass.
We implemented an additional GDSII generator in KLayout Python to
exercise width and spacing on four metals and exact size on the contact
and three vias. For each of these 12 rules we used the case table's
dimension $t$ and evaluated $t-g$, $t$, and $t+g$, where $g$ is the
grid step. For a minimum, only the first should fail. For a fixed
square cut, both the smaller and the larger square should fail.

We scored the presence of a Calibre marker under the selected rule
name. All 252 original decisions matched their specifications.
We then lowered eight metal minima by one step and replaced four
exact cut checks with minimum widths in a weak copy of each deck.
A second copy raised the eight minima by one step. We counted an
alteration as detected if any decision changed for that rule and kit.

\begin{table}[H]
\centering
\caption{Sensitivity to deliberate changes. The circuit column counts
a detection in either of the two nominal layouts. Changes were grouped
in 14 deck copies. The counts describe a chosen fault set.}
\small
\begin{tabular*}{\linewidth}{@{\extracolsep{\fill}}lrrr@{}}
\toprule
Change & Instances & Circuit layouts & Boundary probes\\
\midrule
Lower minimum &56&0&56\\
Relax exact cut size &28&0&28\\
Raise minimum &56&6&56\\
\bottomrule
\end{tabular*}
\end{table}
Only the oversized square distinguishes the two cut predicates.
All six circuit detections were amplifier spacing violations.
The expected values share a source with the decks. An incorrect
specification propagated to both can still pass these checks.

\clearpage
\section{Can a reader rebuild a shared circuit?}
\subsection{A source-only handoff}
We tested the smallest release by creating the \kit{mini} source
archive and installing it into a new directory on the same host.
The SDK packages an allowlist of sources, the process
definition, tests, documentation assets, license and checksums.
It excludes native OA databases, GDSII, local site settings and simulator
logs. The receiver therefore has to reconstruct the library and design.
The current standalone package command covers \kit{mini}; all six
other variants are distributed in the public repository.

The installed source passed reconstruction and documentation checks.
Repackaging it reproduced the 2,686,729-byte ZIP exactly.
The OA ring test from this installation reproduced the complete JSON
report byte for byte, including six schematic and six extracted
frequencies. Both runs used the same host and tool versions.

\lead{A failed handoff and its cause}
Running the ring script directly from the exported runtime library
failed when the script tried to load the process definition. That
directory contained the editor resources but lacked the source
definition expected by the physical test. The working procedure
retains the installed source tree and sets \texttt{OPENPDK\_SDK} to
its root before running the test. A usable library and a reproducible
research archive have different file requirements.

\subsection{End-to-end protocol for all seven kits}
We exported the saved \kit{mini} operational transconductance amplifier
(OTA) and regenerated the other six OTAs and all seven rings with the
OA backend. Calibre checked the layout against the rules, compared
the extracted devices with the source circuit and extracted the
interconnect network. Spectre then evaluated the schematic and
extracted circuits under the same stimuli.

\begin{figure}[H]
\centering
\includegraphics[width=.50\linewidth]{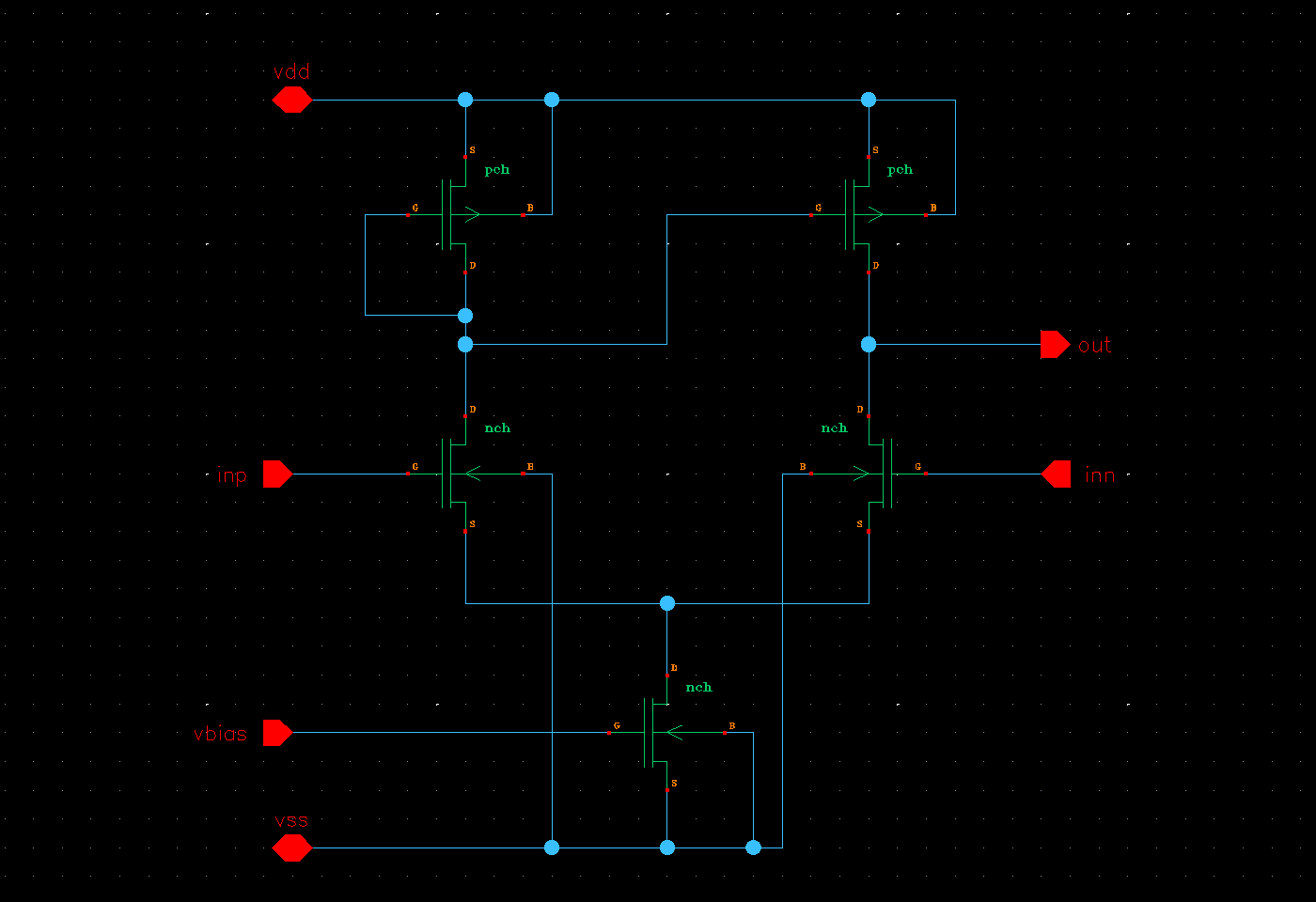}\hfill
\includegraphics[width=.34\linewidth]{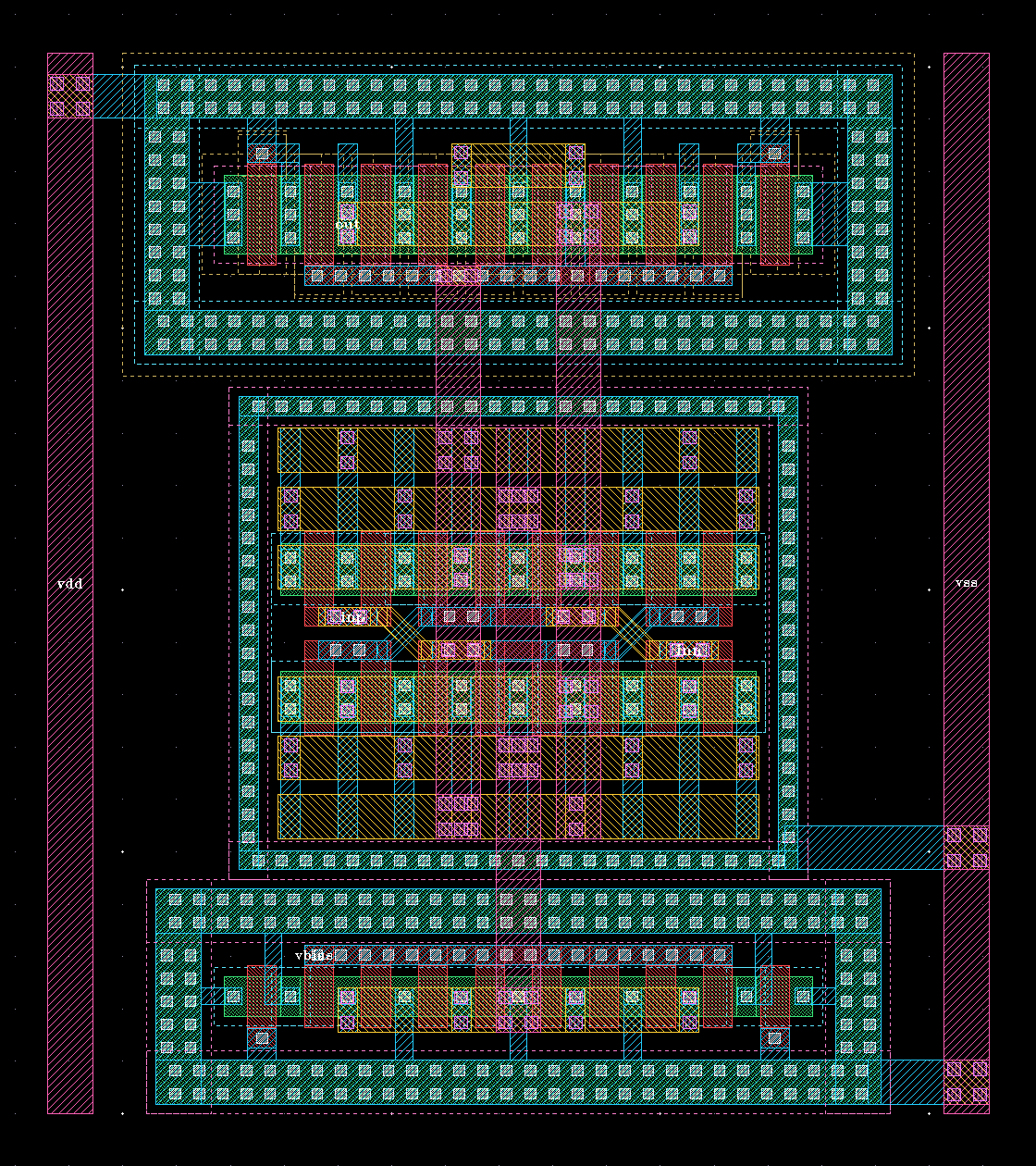}
\caption{The five-transistor OTA in the \kit{mini} manual \cite{repo}.
The current mirror, input pair and tail device occupy successive rows
in the layout. Physical body contacts connect the devices to the supply
network. Numerical results are from the verification runs.}
\end{figure}

\clearpage
\section{End-to-end results}\label{sec:electrical}
\subsection{Connectivity and negative controls}
All 14 nominal layouts passed the 44-rule decks and returned
\texttt{CORRECT} in LVS. Extraction yielded eight nets per OTA and
seven per oscillator. The verification scripts also inserted an
undersized metal shape, removed a body contact and introduced a
transistor-width mismatch in separate copies of each design.
An additional control shorted two oscillator stages. All
$14\times3+7=49$ faults triggered the expected rejection checks.

\subsection{Amplifier bias and bandwidth}
For each OTA we used a 1\,pF load, a fixed common-mode voltage and
a fixed tail bias across the three corners. Opposite 0.5\,V phasors
produce a 1\,V differential excitation. The simulation measures gain
at 10\,Hz and interpolates the 0\,dB crossing on a logarithmic
frequency axis. Across 21 pairs at 27$^\circ$C, the unity-gain
frequency decreased by 0.34--1.70\% (median 0.91\%) after extraction.
\begin{table}[H]
\centering
\caption{OTA results at the typical corner, 27$^\circ$C and
1\,pF. Voltages are in V. $A$ is schematic gain at 10\,Hz in dB.
$f_u$ is in MHz and $\Delta V$ is extracted minus schematic DC output in mV.}
\small
\begin{tabular*}{\linewidth}{@{\extracolsep{\fill}}lrrrrrrr@{}}
\toprule
Kit & $V_{DD}$ & $V_{CM}$ & $V_{bias}$ & $A$ & $f_u$ (pre) & $f_u$ (post) & $\Delta V$ \\
\midrule
mini    &1.2&0.85&0.59&35.51&28.42&27.98&1.004\\
mock180 &1.8&1.05&0.63&38.02&40.11&39.64&1.999\\
mock130 &1.2&0.75&0.50&35.36&55.83&55.27&1.478\\
mock90  &1.2&0.75&0.49&27.15&54.25&53.75&0.316\\
mock65  &1.2&0.84&0.57&28.97&26.26&26.13&0.258\\
mock40  &1.1&0.80&0.55&21.72&30.06&29.89&0.039\\
mock28  &0.9&0.72&0.49&30.34&26.50&26.39&0.579\\
\bottomrule
\end{tabular*}
\end{table}

\subsection{From geometry to capacitance}
For each OTA we attached a connected patch of second metal to the output
and reran extraction. The added union area, excluding overlap, was
$0.40\,\um^2$. With the kit's area coefficient of
$0.30\,\mathrm{fF}/\um^2$, the expected increment was $0.120$\,fF.
The observed increments ranged from 0.11963 to 0.11988\,fF. The largest
absolute difference was 0.00037\,fF. This tests layer identity, net
assignment, and units together. It cannot establish the physical accuracy
of the coefficient used to construct the expectation.

\lead{Intervening on resistance}
At the typical corner we retained the capacitors and set extracted
interconnect resistors to $100\,\mu\Omega$ each. The largest absolute
DC discrepancy fell from approximately 2\,mV to less than
$0.03\,\mu$V. The residual is a numerical comparison, not a precision
claim. The intervention implicates the resistance network collectively
without identifying a single dominant wire. 

\clearpage
\subsection{Oscillator loading and extracted delay}
The oscillator connects five inverters in a loop. Each drives the next
stage and a capacitor to ground. For each slow (SS), typical (TT), and
fast (FF) corner we run separate 5 and 20\,fF loads at 27$^\circ$C.
The 32\,ns transient measurement interpolates rising half-supply
crossings at one node. For the last nine such times $t_0,\ldots,t_8$,
the reported frequency is $8/(t_8-t_0)$. We measure the relative
frequency reduction at fixed kit, corner, and per-stage load $C$ as
\[
   D(C)=100\left(1-\frac{f_{\mathrm{post}}(C)}{f_{\mathrm{pre}}(C)}\right)\%.
\]
\begin{table}[H]
\centering
\caption{Five-stage ring at TT. Channel length $L$ is in nm,
widths in \um{}, and frequencies in GHz. Supply voltages match the OTA
table. The nominal kit label need not equal the chosen channel length.}
\small
\begin{tabular*}{\linewidth}{@{\extracolsep{\fill}}lrrr rrrr@{}}
\toprule
& & & & \multicolumn{2}{c}{5 fF per stage} & \multicolumn{2}{c}{20 fF per stage}\\
\cmidrule(lr){5-6}\cmidrule(l){7-8}
Kit & $L$ & $W_n$ & $W_p$ & Pre & Post & Pre & Post \\
\midrule
mini &180&1.0&2.30&1.3838&1.2260&0.7172&0.6714\\
mock180 &180&1.0&2.60&2.4749&2.1935&1.3148&1.2290\\
mock130 &130&1.0&2.40&3.2346&2.9517&1.6659&1.5837\\
mock90 &90&1.0&2.40&4.5415&4.2299&1.9939&1.9265\\
mock65 &60&1.0&1.90&5.1384&4.8841&2.0423&1.9926\\
mock40 &40&1.0&2.00&5.9182&5.6962&2.0654&2.0273\\
mock28 &30&0.8&0.96&10.3410&10.1385&3.4155&3.3868\\
\bottomrule
\end{tabular*}
\end{table}
\begin{figure}[H]
\centering
\includegraphics[width=.94\linewidth]{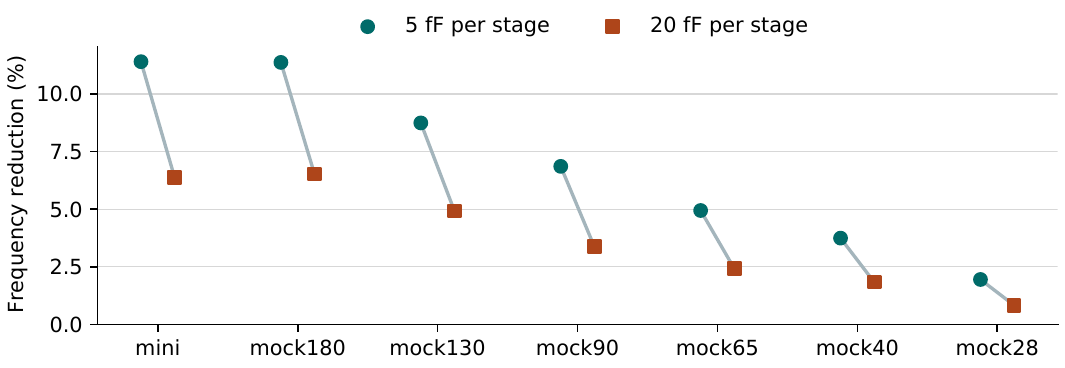}
\caption{Relative frequency reduction after extraction.
Markers show TT, vertical bars span SS, TT and FF, and segments pair
loads within a kit. The spans describe corners, not confidence intervals.}
\end{figure}

In all 21 matched kit--corner comparisons, $D(5\,\mathrm{fF})$ exceeded
$D(20\,\mathrm{fF})$. The median fell from 6.86\% to 3.37\%.
A fixed parasitic capacitance represents a smaller share of a larger
total load. This is consistent with the observed direction, although
resistance and changes in slew also enter the extracted delay.

The extracted TT frequency ratio of \kit{mock28} to \kit{mock130} fell
from 3.43 to 2.14 as load increased. A benchmark that reports just the
first ratio obscures this dependence. Neither ratio isolates technology
scaling because supply, transistor dimensions, models, and interconnect
geometry differ between the designs.

\clearpage
\section{A digital full flow on the same kit}\label{sec:digital}
The analog experiments establish that the released models, layout
generators, verification decks and extraction rules support custom
analog design. This section tests how far the same description
reaches: whether the \kit{mock28} definition, without modification,
also carries the full digital implementation flow---standard-cell
generation, library characterization, logic synthesis, place and route,
static timing analysis and full-chip physical verification. All gates
and checks below run against the released \texttt{mock28.drc},
\texttt{mock28.lvs} and \texttt{mock28.pex} decks as distributed,
substituting only the top-cell name. The digital-design tools are
separately licensed Synopsys tools; their versions are listed in the
appendix.

\subsection{A generated standard-cell library}
\lead{Cell architecture}
We laid out a 12-track, boundary-with-poly, tapless cell frame on the
\kit{mock28} grid: a $0.170\times1.800\,\um{}$ site, strictly
one-dimensional polysilicon, boundary poly shared with the neighboring
cell, and no substrate contact inside logic cells---well and substrate
taps live in a separate tap cell, as in modern foundry libraries.
Spectre calibration at $L=28$\,nm fixed $W_n=W_p=0.42\,\um{}$, which
holds inverter rise/fall skew below 2.5\%; stronger drivers reuse the
same drawing with 2, 4 and 8 fingers.

\lead{What the library contains}
The generator covers 54 cells in seven families: fillers, tap and tie
cells; inverters and buffers with a clock-buffer branch and a delay
cell; NAND, NOR, AND and OR gates in two drive strengths; AOI and OAI
compound gates; XOR, XNOR and multiplexers; half and full adders; and
six flip-flop or latch cells including asynchronous set, clear and
complementary-output variants. Transistor placement and diffusion sharing are
solved with an SMT solver \cite{z3}, routing runs on a half-CPP track
grid, and KLayout merges the result into GDSII. Generating all 54
cells, with every check below, took 159.8\,s in parallel.

\lead{Six gates against the released decks}
Every logic cell passes: per-cell DRC (54/54, all 44 rules, no
violations); a four-row abutment array that joins every cell in four
orientations with taps and fillers under one DRC run; physical-body
LVS against an adjacent tap cell with no virtual connect (49/49
\texttt{CORRECT}); a pin-escape check that requires each signal pin to
place a via and escape the cell boundary while the combined array
still passes DRC and LVS independently; xRC extraction; and Spectre
truth-table and timing checks (49/49 each). The gates caught real
defects that per-cell checking alone would have released: a 15\,nm
metal overhang in two cells that violates spacing once rows abut, an
internal flip-flop node whose name collided with an output pin under
case-insensitive comparison, and two cells whose pins escaped with a
spacing violation that the array run then caught.

\begin{figure}[H]
\centering
\includegraphics[width=.70\linewidth]{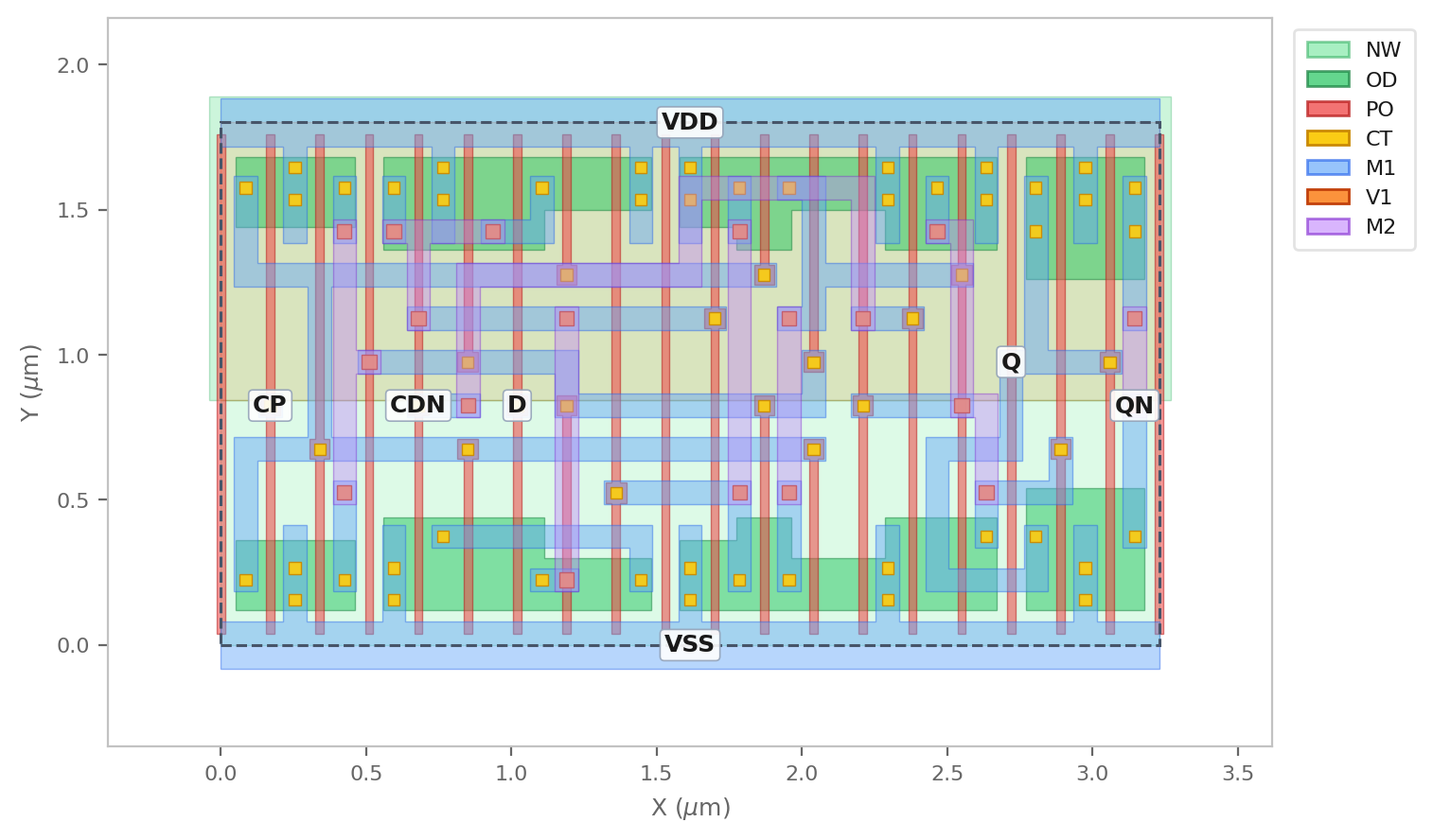}
\caption{The generated asynchronous-clear flip-flop DFCND1 (30
transistors, $3.23\times1.80\,\um{}$, 19 sites). Polysilicon is
strictly one-dimensional and the dashed boundary is shared with
neighboring cells; tap cells carry the body contacts. Pin labels are
read back from the released stream layers.}
\end{figure}

\subsection{Characterization into digital views}
\begin{figure}[H]
\centering
\includegraphics[width=.94\linewidth]{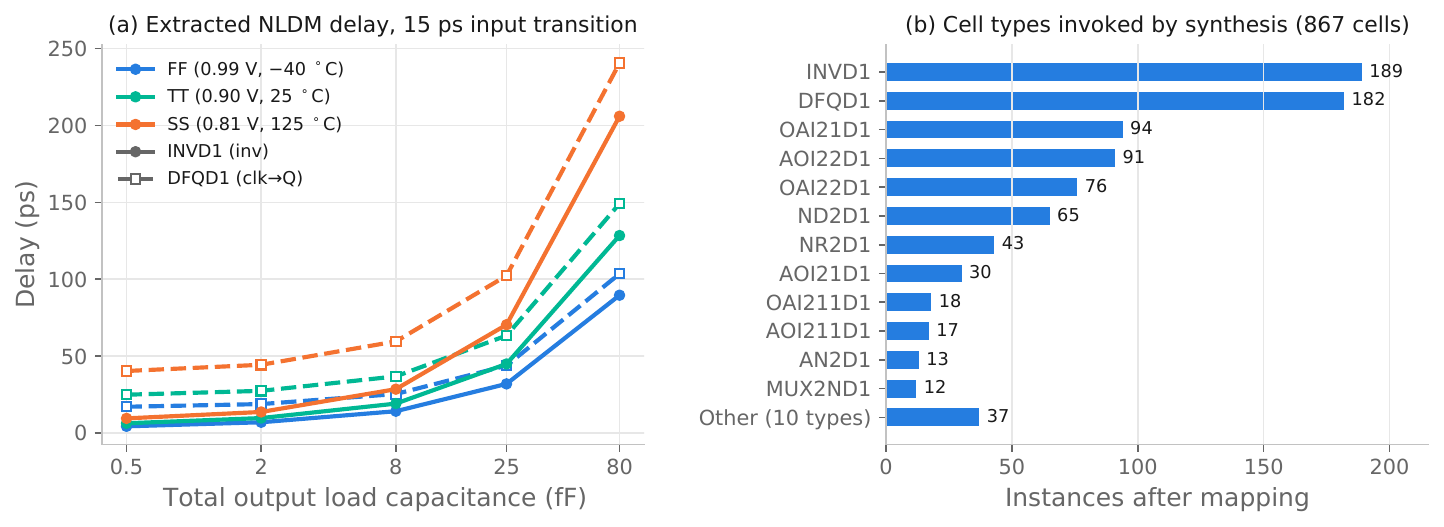}
\caption{(a) NLDM delay of INVD1 (solid) and clock-to-Q delay of
DFQD1 (dashed) at a 15\,ps input transition, read from the
characterized tables at the three \kit{mock28} corners. (b) The 22
cell types invoked by synthesis of \texttt{serv\_riscv\_core}; the
twelve most used are named and the remaining ten are aggregated.}
\label{fig:klib}
\end{figure}

The characterization engine feeds each cell's xRC-extracted netlist to
Spectre 19.1 at the three \kit{mock28} corners: FF
($0.99$\,V, $-40\,^\circ$C), TT ($0.90$\,V, $25\,^\circ$C) and SS
($0.81$\,V, $125\,^\circ$C). Per corner it sweeps a
$5\times5$ input-transition by load grid into NLDM delay and output
transition tables, measures energy-per-cycle internal power, pin
capacitance by charge integration and static leakage, and bisects
setup, hold, recovery and removal constraints to a 10\% degradation of
clock-to-output delay. A QA pass over 162 cell-corner pairs and
2{,}016 NLDM tables reported no issue; for example, the INVD1 delay at
a 15\,ps transition and 2\,fF load is 6.97\,ps (FF), 9.68\,ps (TT) and
13.65\,ps (SS), monotone across corners and in both table indices
[Fig.~\ref{fig:klib}a]. Library Compiler compiled the three
\texttt{.lib} files into \texttt{.db} without an error; an interconnect
technology file (\texttt{.itf}) derived from the kit's four-metal stack
and RC parameters compiled into \texttt{.tluplus} parasitic tables; and
the Library Manager packaged the technology file, LEF and timing into
a 54-cell NDM whose workspace check succeeded. Everything the digital
tools consume is thus derived from the kit's own netlists, decks, stack
parameters and models.

\subsection{From RTL to a checked processor layout}
\lead{Design under test}
The core is SERV \cite{serv}, a bit-serial RV32I (with Zicsr)
processor, packaged with its register-file interface as
\texttt{serv\_riscv\_core} behind Wishbone instruction and data buses
and a 2-bit register-file SRAM port. A 53-instruction machine-code
self-check exercises arithmetic, shifts and signed and unsigned
comparisons, subroutine calls, a 32-bit immediate constant, ten
Fibonacci words written to and re-read from memory, and ends by
writing a completion sentinel.

\lead{A flow-integration fault}
Before the processor, a 16-bit ALU benchmark (\texttt{alu16\_bench})
exercised the flow end to end (577 cells, 4{,}830 transistors; clean
signoff) and exposed a failure mode the analog experiments cannot
produce: the place-and-route tool exports GDSII at $0.0001\,\um{}$
resolution while the cell library uses $0.001\,\um{}$, and a
floating-point transform in the merge script enlarged all top-level
metal a thousandfold at write-out. The full-chip check caught it
immediately; switching to an integer transform let the same check pass.

\lead{Stages and results}
Table~\ref{tab:digital} summarizes the processor run at a 2\,ns
(500\,MHz) clock target. Synthesis maps the core to 867 cells of 22
library types [Fig.~\ref{fig:klib}b] with $1{,}820.09\,\um^2$ of cell
area and $+1.06$\,ns setup slack. Place and route builds 31 cell rows,
inserts 198 tap and 1{,}170 filler cells, synthesizes the clock tree
(182 sinks over two levels through four buffers, 7.7\,ps SS and 4.2\,ps
FF global skew), routes $12{,}404.89\,\um{}$ of wire with 8{,}064 vias
inside a $64.66\times63.00\,\um{}$ die ($4{,}073.58\,\um^2$), and
reports no route DRC, no opens and no shorts, with $119\,\mu$W of
dynamic power at the slow corner.

\begin{table}[H]
\centering
\caption{Digital flow stages for \texttt{serv\_riscv\_core} in
\kit{mock28} at a 2\,ns clock target. Positive slack means the
constraint is met. The gate-level run annotates the routed slow-corner
SDF.}
\label{tab:digital}
\small
\begin{tabular*}{\linewidth}{@{\extracolsep{\fill}}llp{.52\linewidth}@{}}
\toprule
Stage & Tool & Reported result \\
\midrule
RTL simulation & VCS & Self-check passes at cycle 7{,}478 \\
Synthesis & \texttt{dc\_shell} & 867 cells of 22 types, $1{,}820.09\,\um^2$, setup slack $+1.06$\,ns \\
Post-syn sim & VCS & Delay-free gate netlist passes at cycle 7{,}478 \\
Place \& route & \texttt{icc2\_shell} & Die $64.66\times63.00\,\um{}$; 2{,}433 leaf cells; no route DRC, opens or shorts \\
Static timing & \texttt{pt\_shell} & SS setup $+1.0702$\,ns; FF hold $+0.0079$\,ns \\
Gate-level SDF & VCS & Annotated self-check passes at cycle 7{,}478 \\
Full-chip check & Calibre & DRC: 0 of 44 rules violated; LVS: \texttt{CORRECT}, 9{,}604 transistors \\
\bottomrule
\end{tabular*}
\end{table}

PrimeTime reads the routed SPEF with common-path pessimism removal
enabled and reports $+1.0702$\,ns SS setup slack---an implied frequency
above 1\,GHz at the slow corner---and $+0.0079$\,ns FF hold slack
without violations. The hold optimization had applied a 10\,ps
overconstraint; the reported slacks use the original clock definition.
With the routed SDF annotated, the gate-level simulation reaches the
completion sentinel at cycle 7{,}478 and passes all checks, the same
cycle as the delay-free runs.

\lead{Full-chip signoff}
Signoff merges the routed top-level geometry with the transistor-level
cell GDS into one stream file and expands the gate-level netlist to a
transistor-level CDL. Against the unmodified decks, the merged layout
violates none of the 44 DRC rules, and LVS returns \texttt{CORRECT}
comparing 4{,}802 NMOS and 4{,}802 PMOS devices (9{,}604 transistors),
199 ports and 2{,}520 networks after reduction, with no virtual
connect. The seven stages from RTL simulation to this comparison ran
in 93.06\,s on the same host as the analog experiments.

\begin{figure}[H]
\centering
\includegraphics[width=.88\linewidth]{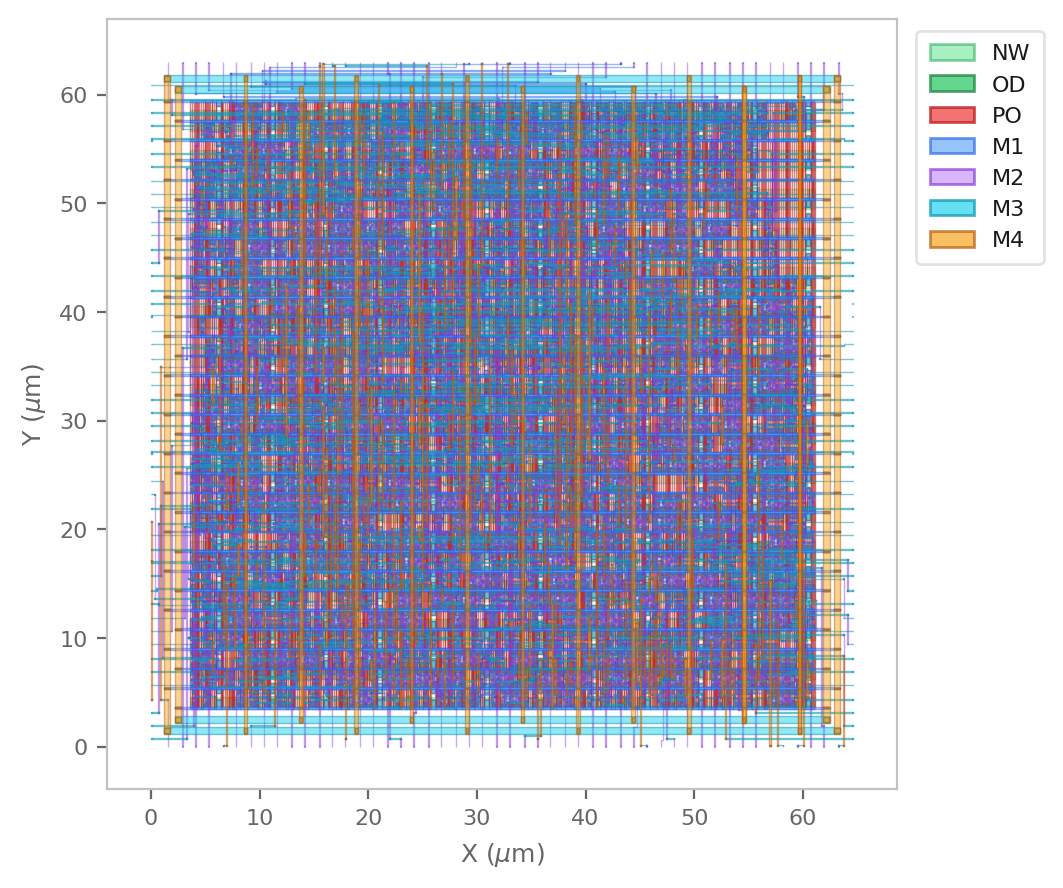}
\caption{Merged full-chip layout of \texttt{serv\_riscv\_core}
($64.66\times63.00\,\um{}$), the geometry checked by the full-chip DRC
and LVS runs, showing the two-metal power ring and vertical M4 power
stripes across 31 standard-cell rows.}
\label{fig:riscv}
\end{figure}

\lead{Analog and digital flows on one kit: mixed-signal usability}
Table~\ref{tab:mixed} places the analog and digital experiments side by
side on \kit{mock28}. Both flows consume the exact same process
definition, stream map, BSIM4 model cards and unmodified verification
decks, while sharing no circuit design files. On the analog side, the
five-transistor OTA and five-stage ring oscillator exercise schematic
capture, parameterized custom layout, post-layout Spectre simulation,
geometric capacitance extraction and 49 injected fault controls across
the 44-rule decks. On the digital side, the same decks and models carry
54 generated standard cells through extracted three-corner
characterization and take a 9{,}604-transistor RV32I processor through
synthesis, place and route, static timing analysis, SDF simulation and
full-chip signoff. Together, the two flows demonstrate that one
OpenPDK definition is usable for mixed-signal design: custom analog
blocks and synthesized digital subsystems can be built, characterized
and physically verified against a single consistent process baseline
without maintaining separate foundry kits.

\begin{table}[H]
\centering
\caption{Shared \kit{mock28} artifacts across the custom analog flow
and the full digital implementation flow. Both flows use the same
unmodified process definition, models and 44-rule Calibre decks.}
\label{tab:mixed}
\small
\begin{tabular}{@{} >{\raggedright\arraybackslash}p{.20\linewidth} >{\raggedright\arraybackslash}p{.36\linewidth} >{\raggedright\arraybackslash}p{.38\linewidth} @{}}
\toprule
Shared PDK layer & Analog flow (\texttt{ota5t}, \texttt{ring5}) & Digital full flow (54-cell library and \texttt{serv\_riscv\_core}) \\
\midrule
Process \& stream map & OA PCells and custom Virtuoso layout & 12-track BWP12T cells and 4-metal ICC2 P\&R \\
Models \& RC stack & Spectre pre/post-layout AC and transient & Spectre xRC K-lib (3 corners, 2{,}016 NLDM tables) and \texttt{.tluplus} \\
DRC deck (44 rules) & 14/14 nominal pass; 252 boundary probes & 54/54 cells, 4-row abutment, pin-escape, full-chip 0/44 \\
LVS \& xRC decks & \texttt{CORRECT} (5--10 MOS); $0.40\,\um^2$ C-patch test & \texttt{CORRECT} (49/49 cells; 9{,}604 MOS full-chip, no virtual connect) \\
\bottomrule
\end{tabular}
\end{table}

\section{Implications for publishing circuit designs}
\lead{What a reader can reproduce}
The oscillator result addresses the experiment in the introduction.
A reader can change the load, keep the extracted network fixed and
recover a different frequency ratio for the two designs. The OTA
example permits a different intervention. The reader can change
a metal polygon and verify the capacitance increment after extraction.
The digital experiment adds a different form of reproducibility: the
library views and the processor flow are derived artifacts, so a
reader with digital-tool licenses can regenerate them from the kit
instead of requesting a proprietary library.
All of these experiments require a process definition that the
receiving laboratory can actually use. A static plot or final netlist
alone supports only part of any of them.

\lead{A release protocol}
For a new circuit, select a public kit revision before sizing the
devices. For a port, first identify which functionality, specifications
and design ideas the author has authority to share. Then implement
the circuit against the new kit and publish its own results. A useful
archive records at least the following information.
\begin{enumerate}
\setlength{\itemsep}{1pt}\setlength{\parskip}{0pt}
\item The design license, attribution, process identifier and immutable
source revision, together with the origin of any local modifications.
\item Editable circuit and layout sources or generators, device
options, library mapping and instructions for rebuilding native views.
\item Tool versions, backend, corner includes, testbench, initial
conditions, load placement, extraction settings and measurement code.
\item Reference outputs with units and tolerances, plus at least one
example of a change that should fail a physical check.
\end{enumerate}
This package also defines the task for an AI-assisted design study.
Two agents can receive the same circuit, constraints and measurement
scripts. An author can publish the changes that each agent made and
let others test the trade-offs. No restricted files need be supplied
to an external service for the public example.

\lead{Scope of the evidence}
The SDK and original example kits are released under MIT terms.
Third-party tools and a contributor's design retain their own terms.
The six synthetic variants use separately parameterized BSIM4 cards
fitted to selected local simulation observations. Vendor decks and
raw reference traces are outside the release. The supplied circuits
are regression examples whose targets were available during development.
The ring test requires a frequency decrease after extraction. Its
magnitude and load dependence carry more information than its sign.
Two circuits do not establish model accuracy for other topologies,
noise, mismatch or temperature. The digital results inherit the same
model limitations, and the standard-cell library and processor run
exercise the flow end to end without qualifying the library for
arbitrary designs. Likewise, demonstrating both custom analog and
automated digital flows on the same unmodified kit establishes
process-level usability for mixed-signal design, whereas integrating an
analog macro and a digital core on one die with analog--mixed-signal
co-simulation remains outside this study. SERV remains the work of its
author under its own license. No results here constitute silicon
validation or manufacturing signoff.

\section{Conclusion}
OpenPDK lets the author of a circuit share the library needed to
edit, check, extract and simulate a public implementation. The
source-only handoff shows why the definition, generators and tests
belong alongside the design. The seven kits demonstrate a common
commercial-tool custom analog procedure across multiple synthetic
nodes, verified end to end on a five-transistor amplifier and a ring
oscillator. The same unmodified definition also carries the complete
digital implementation flow: a generated 54-cell library, characterized
from the kit's own xRC extraction and Spectre models, takes an
open-source RISC-V processor core through logic synthesis, place and
route, static timing analysis, SDF simulation and full-chip physical
verification under the same decks that audit the analog examples.
Together, the analog and digital results show that one open-source
process definition can support mixed-signal design experimentation in
commercial EDA flows. For an existing commercial design, the starting
point remains a review of what the author may disclose and an
independently measured public implementation.

\clearpage
\appendix
\section{Reproduction notes}
\lead{Source and environment}
Commit \texttt{d0206040c0002877ec39ab357de06eb175c5ef7d} \cite{repo}.
The SDK and supplied kits use the MIT license. The OA runs require
separately licensed tools. We used Python 3.9, KLayout Python 0.30.2,
Virtuoso IC6.1.8-64b.500.8, Spectre 19.1.0.199.isr2, and Calibre
2023.2\_16.9. The TED delivery was included in the portable comparison.
We did not test equivalence of OA and TED circuit outputs.

\lead{Digital flow}
The standard-cell library, characterization and processor results of
Section~\ref{sec:digital} were produced on the same host against the
\kit{mock28} kit at the same revision, with SERV at commit
\texttt{f200eb2}. We used Spectre 19.1.0.199.isr2, Calibre
2023.2\_16.9, KLayout Python 0.30.2, Synopsys \texttt{lc\_shell}
S-2021.06-1, \texttt{dc\_shell}, \texttt{icc2\_shell} and
\texttt{pt\_shell} S-2021.06-SP5, and VCS S-2021.09-SP1. The copied
reports in \texttt{data/digital/} record the library signoff
(54/54 generated cells, 159.8\,s), the characterization QA (162
cell-corner pairs, 2{,}016 NLDM tables, no issue), the 16-bit ALU
integration run (577 cells, clean signoff) and the seven-stage
processor flow (93.06\,s); \texttt{analyze.py} verifies and prints
these indicators from the copied files.

\lead{Example commands}
Run at the repository root, varying \texttt{p} across the seven kits.
For the \kit{mini} OTA use \texttt{--saved} in place of \texttt{--backend oa}.
Omit \texttt{--oa} for a source-only comparison.
\begin{small}
\begin{verbatim}
export OPENPDK_SDK="$PWD"
p=mock28
python3 -m sdk reproduce "$p" --oa
python3 -m sdk doc "$p" --check
out=$(mktemp -d)
e=pdks/$p/qa/e2e
python3 "$e/ota5t/verify.py" --backend oa --output "$out/a-$p"
python3 "$e/ring5/verify.py" --backend oa --work "$out/r-$p" \
    --output "$out/$p.json"
\end{verbatim}
\end{small}
For the source handoff, start at the repository root and run the
following with the same output directory variable.
\begin{small}
\begin{verbatim}
python3 -m sdk package mini "$out/send.zip"
python3 -m sdk install "$out/send.zip" "$out/receiver"
cd "$out/receiver" && export OPENPDK_SDK="$PWD"
python3 pdks/mini/qa/e2e/ring5/verify.py --backend oa \
    --work "$out/replay" --output "$out/recipient.json"
\end{verbatim}
\end{small}
\end{document}